\documentclass[letterpaper, 10 pt, conference]{ieeeconf}
\IEEEoverridecommandlockouts
\usepackage{lipsum}
\usepackage{amsmath,amssymb,mathtools}

\usepackage{amsthm}
\usepackage{algorithmic}
\usepackage{algorithm}
\usepackage{array}
\usepackage{stfloats}
\usepackage{booktabs,array,longtable}
\let\labelindent\relax
\usepackage{enumitem}
\usepackage[hidelinks]{hyperref}
\usepackage[capitalise]{cleveref}
\usepackage{url}
\usepackage{verbatim}
\usepackage{multirow}
\usepackage{tikz,tikzscale}
\usetikzlibrary{arrows.meta}
\usepackage{graphicx}
\usepackage{subcaption}
\usepackage{cite}
\usepackage{epsfig}
\usepackage{textcomp}
\usepackage{xcolor}
\usepackage{cases}
\graphicspath{{figures/}}

\newcommand{\Ge}{\Gamma_\mathrm{out}}
\newcommand{\Gw}{\Gamma_\mathrm{W}}
\newcommand{\ip}[2]{\left\langle #1,#2\right\rangle}

\newtheorem{assumption}{Assumption}[section]
\newtheorem{theorem}{Theorem}[section]

\newtheorem{proposition}{Proposition}[section]
\newtheorem{corollary}{Corollary}[section]

\crefname{assumption}{Assumption}{Assumptions}
\Crefname{assumption}{Assumption}{Assumptions}
\crefname{theorem}{Theorem}{Theorems}
\Crefname{theorem}{Theorem}{Theorems}
\crefname{proposition}{Proposition}{Propositions}
\Crefname{proposition}{Proposition}{Propositions}
\crefname{corollary}{Corollary}{Corollaries}
\Crefname{corollary}{Corollary}{Corollaries}

\newlist{assumptionlist}{enumerate}{1}
\setlist[assumptionlist]{label=(\roman*),ref=\theassumption(\roman*)}
\crefname{assumptionlisti}{Assumption}{Assumptions}
\Crefname{assumptionlisti}{Assumption}{Assumptions}

\newlist{theoremlist}{enumerate}{1}
\setlist[theoremlist]{label=(\roman*),ref=\thetheorem(\roman*)}
\crefname{theoremlisti}{Theorem}{Theorems}
\Crefname{theoremlisti}{Theorem}{Theorems}

\title{\LARGE \bf
Finite-Horizon Linear Quadratic Tracking Control of Two-Dimensional Pedestrian Flow
}
\author{Brian Block and Nikolaos Bekiaris-Liberis
\thanks{Funded by the European Union (ERC, C-NORA, 101088147). Views and opinions expressed are however those of the authors only and do not necessarily reflect those of the European Union or the European Research Council Executive Agency. Neither the European Union nor the granting authority can be held responsible for them.}
\thanks{The authors are with the Department of Electrical and Computer Engineering, Technical University of Crete, Chania, Greece. Emails: bblock@tuc.gr and nlimperis@tuc.gr.}%
}
\begin{document}
\maketitle
\thispagestyle{empty}
\pagestyle{empty}

\begin{abstract}
This paper proposes a linear quadratic (LQ) tracking controller for crowd evacuation. A variable speed factor, which acts as the control variable, is applied on a nonlinear, two-dimensional pedestrian flow partial differential equation (PDE) model. The model is linearized around a nominal solution and it is proven that the time-dependent state operator defines a strongly continuous evolution family and the control operator is bounded. Then, a finite-horizon LQ tracking problem is solved, and the existence and uniqueness of the resulting optimal controller are established. The control performance is evaluated on the linear model and it is shown that evacuation time is decreased by 10$\%$ and maximum crowd density is decreased by 42$\%$, while keeping pedestrian speed within reasonable bounds.
\end{abstract}

\section{Introduction}
As in vehicular traffic, pedestrian flow can exhibit congestion, which increases travel times and poses significant safety risks \cite{Helbing_2000}. These risks are particularly important in evacuation scenarios, where congestion may contribute to dangerous crowd dynamics, including crowd crush and other evacuation hazards \cite{Helbing_2000,Kachroo_Amin_Wadoo_Al-nasur_Shende_2008}. Furthermore, high pedestrian densities can increase the risk of disease transmission \cite{Delis_Bekiaris-Liberis_2026,Haghani_2022}.

Pedestrian dynamics can be modeled microscopically, by describing the motion and interactions of individual pedestrians \cite{Helbing_2000}, or macroscopically, by treating the crowd as a continuous flow \cite{Molinari_Block_Stockar_Sacone_2026,Hughes_2002,Di_Francesco_Markowich_Pietschmann_Wolfram_2011,Amadori_2023,Delis_Bekiaris-Liberis_2026}. Macroscopic models describe pedestrian density and motion through PDEs and, even though they impose mathematical challenges, they provide a compact formulation that can facilitate control design. First-order PDE models contain a density conservation law together with a static, density-dependent velocity relation \cite{Hughes_2002,Di_Francesco_Markowich_Pietschmann_Wolfram_2011,Colombo_Gokieli_Rosini_2018}, whereas second-order models additionally describe the evolution of pedestrian velocity \cite{Kachroo_Amin_Wadoo_Al-nasur_Shende_2008,Delis_Bekiaris-Liberis_2026,Molinari_Block_Stockar_Sacone_2026}. Although these models are two-dimensional, one-dimensional formulations can be appropriate for predominantly unidirectional pedestrian movement, such as road running races \cite{Molinari_Block_Stockar_Sacone_2026} or flow along confined corridors \cite{Di_Francesco_Markowich_Pietschmann_Wolfram_2011,Zhang_Jia_2021}. Evacuation in rooms with spatially localized exits generally involves multidirectional movement, motivating the use of two-dimensional models.

Different control strategies have been developed to mitigate congestion and improve evacuation performance, including inflow regulation \cite{Zhang_Jia_2021,Shende_Singh_Kachroo_2011}, speed regulation \cite{Kachroo_Amin_Wadoo_Al-nasur_Shende_2008,Delis_Bekiaris-Liberis_2026,Shende_Singh_Kachroo_2011,Lopez-Carmona_Paricio_Garcia_2023}, and route guidance \cite{Herzog_Pietschmann_Winkler_2023}. In \cite{Zhang_Jia_2021}, a feedback inflow controller was developed to reduce congestion in one-dimensional bidirectional corridors, while \cite{Shende_Singh_Kachroo_2011} proposed an optimization-based feedback strategy for pedestrian evacuation via speed and inflow regulation using ordinary differential equation (ODE) models. In \cite{Lopez-Carmona_Paricio_Garcia_2023}, model predictive control was employed to regulate pedestrian density through discrete speed instructions, using models identified from microscopic evacuation simulations. The influence of pedestrian speed manipulation on disease transmission in a second-order PDE model was investigated in \cite{Delis_Bekiaris-Liberis_2026}. Also, \cite{Herzog_Pietschmann_Winkler_2023} developed an optimal control framework for a first-order PDE-ODE model, in which agents influenced pedestrians through local attraction.

\begin{figure}[t!]
    \centering
    \includegraphics[width=\linewidth]{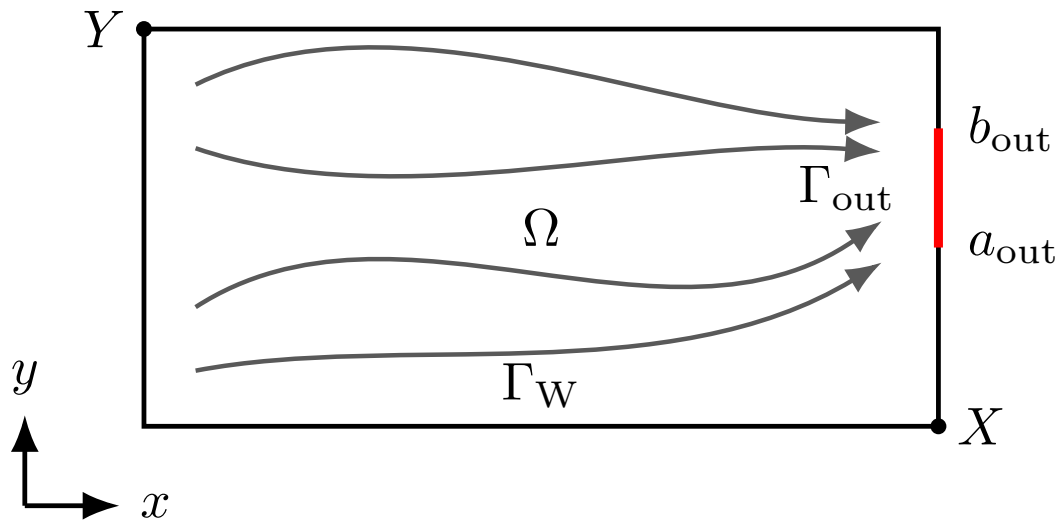}
    \caption{Two-dimensional room with exit $\Gamma_\mathrm{out}$ and walls $\Gamma_\mathrm{W}$.}
    \label{fig:domain}
    \vspace{-1em}
\end{figure}

Motivated by variable speed limit control for vehicular traffic \cite{Block_Stockar_2024,Karafyllis_Papageorgiou_2019,Block_Stockar_2026,Carlson_Papamichail_Papageorgiou_2011}, this paper develops a finite-horizon linear quadratic tracking (LQT) controller for a two-dimensional, hyperbolic, pedestrian flow PDE \cite{Colombo_Gokieli_Rosini_2018}. A distributed speed factor as the control input to regulate pedestrian density, while preserving the prescribed routing field, which depends only on the geometry of the domain (see \cref{fig:domain}). Unlike existing LQ formulations for hyperbolic PDEs \cite{Block_Stockar_2024,Block_Stockar_2026,Aksikas_Fuxman_Forbes_Winkin_2009}, the nonlinear model is linearized about a time-dependent nominal evacuation trajectory (rather than a stationary equilibrium), resulting in a nonautonomous linear control system. Sufficient conditions for the well-posedness of the linearized system are established, and the existence and uniqueness of the optimal LQT controller are characterized through an operator-valued Riccati equation. Numerical simulations demonstrate that the proposed controller achieves a faster evacuation time than the uncontrolled case and lowers the maximum density.

This paper is structured as follows. \cref{sec:model} gives the pedestrian flow model and problem statement. \cref{sec:Linearization} establishes the existence of a nominal solution and linearizes the model around it. \cref{sec:LQT} presents the finite-horizon control problem and proves the existence of the optimal tracking controller. The performance of the controller is analyzed in \cref{sec:Results} and concluding remarks are given in \cref{sec:Conc}.

\section{Model Description}\label{sec:model}

\subsection{Domain}
Consider a rectangular room of length $X$ and width $Y$ with one exit, as in \cref{fig:domain}. The domain $(x,y)\in\Omega\subset\mathbb{R}^2$ is
\begin{equation}\label{eq:GeometryDomain}
    \Omega = (0,X) \times (0,Y).
\end{equation}
The boundary of the domain $\partial\Omega$ is made up of an exit $\Ge$ and walls $\Gw$,
\begin{equation}\label{eq:WallsandExits}
    \begin{aligned}
        \partial\Omega &= \Gw \cup \Ge,\\
        \Ge &= \{X\} \times (a_\mathrm{out},b_\mathrm{out}), \; \Gw = \partial\Omega \setminus \Ge.
    \end{aligned}
\end{equation}
The exit is constrained to the right wall at $x=X$ and its opening is defined by $y\in(a_\mathrm{out},b_\mathrm{out})$, where $a_\mathrm{out}$ is the lower and $b_\mathrm{out}$ is the upper end. Inflow is not considered in order to obtain well-posedness of the system from the results in \cite{Colombo_Gokieli_Rosini_2018}.

\subsection{Hyperbolic PDE Model}
The pedestrian flow model is a first-order, two-dimensional hyperbolic PDE \cite{Hughes_2002} with an elliptic potential routing field \cite{Colombo_Gokieli_Rosini_2018}. The density $\rho=\rho(x,y,t)$ dynamics are
\begin{equation}\label{eq:HughesContinuity}
    \rho_t + (\rho v(\rho)w_1)_x + (\rho v(\rho)w_2)_y = 0,
\end{equation}
with initial and boundary conditions
\begin{equation}\label{eq:ContinuityICandBC}
    \begin{aligned}
        \rho(x,y,0) &= \rho_0(x,y), & (x,y)\in\Omega,\\
        \rho(x,y,t) &= 0, & (x,y,t)\in \partial\Omega \times \mathbb{R}_{>0},
    \end{aligned}
\end{equation}
where $v(\rho)$ is the speed of pedestrians and $w_1$, $w_2$ are the $x$ and $y$ components, respectively, of the routing direction vector $w(x,y) = [w_1(x,y),w_2(x,y)]^T$. The boundary condition $\rho(x,y,t) = 0$ is understood in the sense of conservation laws and is consistent with the no inflow condition \cite{Colombo_Rossi_2015,Colombo_Gokieli_Rosini_2018}. The speed $v(\rho)$ is a smooth, non-increasing scalar function of density, based on the Greenshields fundamental diagram
\begin{equation}\label{eq:Greenshield}
    v(\rho) = V_\mathrm{max}\bigg(1-\frac{\rho}{\rho_\mathrm{max}}\bigg),
\end{equation}
where $V_\mathrm{max}$ is the maximum pedestrian speed and $\rho_\mathrm{max}$ is the jam density such that $v(\rho_\mathrm{max})=0$. The free-flow and congested regimes of pedestrian flow are defined by being either below or above the critical density $\rho_\mathrm{cr}=\rho_\mathrm{max}/2$, respectively. The magnitude of the flow is denoted as $q(\rho)=\rho v(\rho)$. The routing vector $w(x,y)$ is chosen to be a function of the domain geometry only, as in \cite{Colombo_Gokieli_Rosini_2018}, and is given as
\begin{equation}\label{eq:RouteVector}
    w(x,y) = - \frac{\nabla\phi(x,y)}{\sqrt{\theta^2 + \phi_x^2(x,y)+\phi_y^2(x,y)}}.
\end{equation}
Here, $\phi=\phi(x,y)$ is the potential, which is the solution to the eikonal equation on $\Omega$, and $\theta>0$ is a chosen normalization parameter. In order for the problem to be well-posed \cite{Di_Francesco_Markowich_Pietschmann_Wolfram_2011,Colombo_Gokieli_Rosini_2018}, $\phi$ is chosen as the solution to the elliptic equation
\begin{equation}\label{eq:EllipticRouteProb}
    \begin{cases}
        \begin{aligned}
            \phi_x^2+\phi_y^2 - \delta(\phi_{xx}+\phi_{yy}) &= 1, & (x,y)&\in\Omega,\\
            \phi_x\nu_1 + \phi_y\nu_2 & = 0, & (x,y)&\in\Gw,\\
            \phi &= 0, & (x,y)&\in\Ge,
        \end{aligned}
    \end{cases}
\end{equation}
where $\nu=\nu(x,y)=[\nu_1,\nu_2]^T$ is the outward unit normal to $\partial\Omega$ and $\delta>0$ is a regularization parameter. The boundary condition \eqref{eq:ContinuityICandBC} and \eqref{eq:RouteVector} allow for positive outflow on $\Ge$ \cite{Colombo_Gokieli_Rosini_2018}.

\subsection{Control Problem Statement}
A variable speed factor $b=b(x,y,t)$ is introduced into the speed function $v(\rho)$ \cite{Block_Stockar_2024} to control the evacuation of the room under free-flow conditions
\begin{equation}\label{eq:ControlledSpeed}
    v(\rho,b) = b V_\mathrm{max}\bigg(1-\frac{\rho}{\rho_\mathrm{max}}\bigg) = b v(\rho).
\end{equation}
The factor $b$ represents a scaling of the nominal value as in variable speed limit control (see, e.g., \cite{Block_Stockar_2024} for PDE-based, traffic flow control applications), thus, $b>0$ is considered. The goal is to remove the pedestrians from the room faster than a nominal case by tracking a desired, faster evacuation trajectory. The main intuition is, since at exits a congestion/clogging phenomenon may appear, slowing down pedestrians upstream may be beneficial for evacuation time, avoiding a severe capacity drop phenomenon at the exit and leading to smoother overall flow. Besides traffic flow \cite{Carlson_Papamichail_Papageorgiou_2011,Block_Stockar_2024,Karafyllis_Papageorgiou_2019}, such an observation has been made also in pedestrian flow \cite{Delis_Bekiaris-Liberis_2026,Helbing_2000}. 

The complete, nonlinear controlled model is then given as
\begin{equation}\label{eq:NonlinearCtrlModel}
    \begin{cases}
        \rho_t + (\rho b v(\rho)w_1)_x + (\rho b v(\rho)w_2)_y = 0,\\
        \begin{aligned}
            \rho(x,y,0) &= \rho_0(x,y), & (x,y)&\in\Omega,\\
            \rho(x,y,t) &= 0, & (x,y,t)&\in \partial\Omega \times \mathbb{R}_{>0}.
        \end{aligned}
    \end{cases}
\end{equation} 
Because \eqref{eq:RouteVector}, \eqref{eq:EllipticRouteProb} are a function of the geometry of the domain only, they remain unchanged from the addition of control.

\section{Linearization for Control}\label{sec:Linearization}

\subsection{Nominal Solution}
The nominal density solution $\bar{\rho}(x,y,t)$ is a time-dependent trajectory corresponding to the absence of control. The nominal value of the control is $\bar{b}(x,y,t)=1$ such that \eqref{eq:NonlinearCtrlModel} reduces to \eqref{eq:HughesContinuity}, \eqref{eq:ContinuityICandBC}. The nominal density is then the solution to
\begin{equation}\label{eq:NominalProb}
    \begin{cases}
        \bar{\rho}_t + (\bar{\rho} v(\bar{\rho})w_1)_x + (\bar{\rho} v(\bar{\rho})w_2)_y = 0,\\
        \begin{aligned}
            \bar{\rho}(x,y,0) &= \bar{\rho}_0(x,y), & (x,y)&\in\Omega,\\
            \bar{\rho}(x,y,t) &= 0, & (x,y,t) &\in \partial\Omega \times \mathbb{R}_{>0},
        \end{aligned}
    \end{cases}
\end{equation}
where the homogeneous boundary condition in \eqref{eq:NominalProb} is understood in the sense of entropy solutions to scalar conservation laws, following \cite[Def.~2.3]{Colombo_Gokieli_Rosini_2018}. It does not impose a pointwise zero-density trace on outgoing characteristics and therefore permits positive pedestrian outflow through \(\Ge\). The nominal trajectory is assumed to satisfy the following assumption.

\begin{assumption}[Admissible routing field and nominal initial state]\label{ass:nomtrajectory}
    Let $v$ be defined by \eqref{eq:Greenshield}. Assume the following:
    \begin{assumptionlist}
        \item \label{ass:nomtraj1} $\Ge$ is located at the end of an arbitrarily small hallway such that \cite[Prop. 2.2]{Colombo_Gokieli_Rosini_2018} holds, so, $w\in \mathcal{C}^2\left(\overline{\Omega};\mathbb{R}^2\right)$ and
        \begin{equation}\label{eq:characteristicnormals}
            w_1\nu_1+w_2\nu_2 = 0 \text{ }\mathrm{on}\text{ }\Gw,\quad w_1\nu_1+w_2\nu_2 \geq 0 \text{ }\mathrm{on}\text{ }\Ge.
        \end{equation}
        \item The nominal initial density satisfies
        \begin{equation}\label{eq:upperboundondenisty}
            \bar{\rho}_0\in\mathcal{C}^1\left(\overline\Omega\right), \qquad 0\leq\bar{\rho}_0(x,y)\leq\rho_\mathrm{cr}-\varepsilon_0,
        \end{equation}
        for some $\varepsilon_0>0$ and $(x,y)\in\overline{\Omega}$.
        \item \label{ass:nomtraj3} The initial density $\bar{\rho}_0$ and the prescribed routing field $w$ are compatible with the no-inflow boundary geometry.
    \end{assumptionlist}
\end{assumption}

Under these assumptions, a nominal trajectory is constructed locally using the method of characteristics in \cref{prop:NomTraj}.

\begin{proposition}[Local existence of a $\mathcal{C}^1$ nominal trajectory]\label{prop:NomTraj}
    Suppose \cref{ass:nomtrajectory} holds. Then, there exists $T>0$ such that the nominal initial boundary value problem \eqref{eq:NominalProb} admits a unique classical solution $\bar{\rho}\in\mathcal{C}^1\left(\overline{\Omega}\times[0,T]\right)$, satisfying

    \begin{equation}\label{eq:nonnegandsubcritdensity}
        0 \leq \bar{\rho}(x,y,t) \leq \rho_\mathrm{cr}-\frac{\varepsilon_0}{2}, \qquad (x,y,t)\in \overline{\Omega} \times [0,T],
    \end{equation}
    and,
    \begin{equation}
        q'(\bar{\rho}) \geq \frac{V_\mathrm{max}\varepsilon_0}{\rho_\mathrm{max}} > 0.
    \end{equation}
\end{proposition}
\begin{proof}
    Using $q(\rho) = \rho v(\rho)$, \eqref{eq:NominalProb} can be expanded as
    \begin{equation}
        \bar{\rho}_t + q'(\bar{\rho})(w_1\bar{\rho}_x + w_2\bar{\rho}_y) = -q(\bar{\rho})(w_{1,x} + w_{2,y}).
    \end{equation}
    Let the characteristic position starting from $\xi=[\xi_1,\xi_2]^T\in\Omega$ be $\chi(\xi,t)=[\chi_1(\xi,t),\chi_2(\xi,t)]^T$ and let $R(\xi,t)=\bar{\rho}\left(\chi_1(\xi,t),\chi_2(\xi,t),t\right)$. The characteristic equations are
    \begin{subequations}\label{eq:chareqns}
        \begin{align}
            \dot{\chi}_1(\xi,t)
            &=q'\left(R(\xi,t)\right)
            w_1\left(\chi(\xi,t)\right),\\
            \dot{\chi}_2(\xi,t)
            &=q'\left(R(\xi,t)\right)
            w_2\left(\chi(\xi,t)\right),\\
            \dot R(\xi,t)
            &=-q\left(R(\xi,t)\right)
            \left[
            w_{1,x}\left(\chi(\xi,t)\right)
            +w_{2,y}\left(\chi(\xi,t)\right)
            \right],\\
            \chi(\xi,0)&=\xi,\qquad R(\xi,0)=\bar{\rho}_0(\xi),
        \end{align}
    \end{subequations}
    and are considered until trajectories reach the boundary of \(\Omega\). Since the routing field is tangent to \(\Gw\), trajectories do not cross the walls. At \(\Ge\), characteristics are outgoing and leave the domain. No additional boundary data are prescribed along outgoing characteristics, consistent with the conservation-law interpretation of the boundary condition in \eqref{eq:NominalProb}. Since $q$ is smooth, $w\in\mathcal{C}^2\left(\overline\Omega;\mathbb R^2\right)$, and $\bar{\rho}_0\in\mathcal{C}^1\left(\overline\Omega\right)$, \eqref{eq:chareqns} admits unique, local solutions with continuously differentiable dependence on the initial states. Since $\frac{d}{d\xi}\chi(\xi,0)=I$, the characteristic map remains locally invertible for sufficiently small time, and together with \cref{ass:nomtrajectory}, this yields a unique classical solution \cite{Evans_2022}.
    
    Since $q(0)=0$, the state $R=\bar{\rho}(\chi)=0$ is an equilibrium of the density equation along characteristics. By uniqueness and regularity of \eqref{eq:chareqns}, nonnegative initial density remains nonnegative. Furthermore, by \eqref{eq:upperboundondenisty}, $\bar{\rho}_0(x,y)\leq \rho_{\mathrm{cr}}-\varepsilon_0$. Since $\bar{\rho}_0\in\mathcal{C}^1\left(\overline\Omega\right)$, there exists a sufficiently small $T>0$ such that
    \begin{equation}
        \sup_{(x,y)\in\overline{\Omega}}\left|\bar{\rho}(x,y,t)-\bar{\rho}_0(x,y)\right|\leq \frac{\varepsilon_0}{2},\quad t\in[0,T],
    \end{equation}
    which gives \eqref{eq:nonnegandsubcritdensity}. Finally, since
    \begin{equation}
        q'(\rho)=V_{\max}\left(1-\frac{2\rho}{\rho_{\max}}\right),
    \end{equation}
    the free-flow bound gives
    \begin{equation}\label{eq:qprimepos}
        q'(\bar\rho) \geq V_{\max}\left(1-\frac{2(\rho_{\mathrm{cr}}-\varepsilon_0/2)}{\rho_{\max}}\right) = \frac{V_{\max}\varepsilon_0}{\rho_{\max}}>0.
    \end{equation}
    Thus, the nominal solution exists uniquely and remains strictly within the free-flow regime on $[0,T]$.
\end{proof}

\subsection{Linearization Around Nominal Solution}
The perturbations around the nominal solution $(\bar{\rho},\bar{b})$ are
\begin{equation}\label{eq:perturbation}
    r = \rho - \bar{\rho}, \quad u = b - \bar{b}.
\end{equation}
The linear model, using $q(\rho)=\rho v(\rho)$, is then defined as
\begin{equation}\label{eq:LinearModel}
    \begin{aligned}
        r_t &+ (q'(\bar{\rho})w_1r)_x + (q'(\bar{\rho})w_2r)_y \\
        &+ (q(\bar{\rho})w_1u)_x + (q(\bar{\rho})w_2u)_y = 0,
    \end{aligned}
\end{equation}
and it can be written in abstract state space form as
\begin{equation}\label{eq:LinearModelSS}
    \begin{cases}
        \begin{aligned}
            \dot{r}(t) &= \mathcal{A}(t)r(t) + \mathcal{B}(t)u(t),\\
            r(0) &= r_0.
        \end{aligned}
    \end{cases}
\end{equation}
Let \(H=L^2(\Omega)\) and \(U=H^1(\Omega)\), where \(r\in H\) and \(u\in U\), respectively. The time-dependent operators are defined by
\begin{equation}\label{eq:AandBoperators}
    \begin{aligned}
        \mathcal{A}(t)r &= -(a_1r)_x - (a_2r)_y,\\
        \mathcal{B}(t)u &= -(c_1u)_x - (c_2u)_y,
    \end{aligned}
\end{equation}
where $a_i = q'(\bar{\rho})w_i$ and $c_i = q(\bar{\rho})w_i$, for $i= 1,2$. The operator \(\mathcal{A}(t)\) is defined on its domain
\begin{equation}\label{eq:DomainA}
    D(\mathcal A(t))=\bigl\{r\in H:\,(a_1r)_x+(a_2r)_y\in H, r_{\Gamma_-}=0\bigr\}.
\end{equation}
The spatial derivatives in \eqref{eq:DomainA} are understood in the distributional sense \cite{Aksikas_Fuxman_Forbes_Winkin_2009}, and $\Gamma_-$ denotes the incoming boundary,
\begin{equation}\label{eq:incomingboundary}
    \Gamma_-=\{(x,y)\in\partial\Omega:a_1\nu_1+a_2\nu_2<0\}.
\end{equation}
Because the nominal density remains strictly in free flow and \cref{ass:nomtraj1} holds, there are no incoming characteristics, and $\Gamma_-=\emptyset$, so the boundary condition in \eqref{eq:DomainA} is automatically satisfied. Going forward, \(\mathcal{L}(U,H)\) is used to denote the space of bounded linear operators from \(U\) into \(H\).

\begin{proposition}[Evolution family and boundedness of $\mathcal{B}(t)$]\label{prop:AandBops}
    Suppose \cref{ass:nomtrajectory} holds. Then \(\mathcal{A}(t)\), with domain \eqref{eq:DomainA}, defines a strongly continuous evolution family \(\mathcal{E}(t,\tau)\) on \(H\), satisfying
    \begin{equation}\label{eq:strongcontevolutionfam}
        \|\mathcal{E}(t,\tau)\|_{\mathcal{L}(H)} \leq e^{\omega(t-\tau)},\qquad 0\leq \tau\leq t\leq T,
    \end{equation}
    where
    \begin{equation}\label{eq:evolufamomega}
        \omega=\frac{1}{2}\sup_{t\in[0,T]}\|a_{1,x}(t)+a_{2,y}(t)\|_{L^\infty(\Omega)}.
    \end{equation}
    Additionally,
    \begin{equation}\label{eq:boundedB}
        \mathcal{B}(t)\in\mathcal{L}(U,H),\qquad\sup_{t\in[0,T]}\|\mathcal B(t)\|_{\mathcal{L}(U,H)}<\infty.
    \end{equation}
\end{proposition}
\begin{proof}
    By \cref{prop:NomTraj} the nominal trajectory satisfies $\bar{\rho}\in \mathcal{C}^1\left(\overline\Omega\times[0,T]\right)$ and remains strictly in free-flow. Since $q$ is smooth and \(w\in \mathcal{C}^2\left(\overline\Omega;\mathbb R^2\right)\), the coefficients $a_i=q'(\bar\rho)w_i$ belong to $\mathcal{C}([0,T];W^{1,\infty}(\Omega))$. Consequently the quantity $\omega$ in \eqref{eq:evolufamomega} is finite and well-defined and the characteristic initial-value problem admits a unique flow. By \cref{ass:nomtrajectory}, on $[0,T]$, \cref{prop:NomTraj} guarantees strict free-flow conditions and that the characteristic flow of \eqref{eq:LinearModelSS} satisfies \eqref{eq:characteristicnormals}, i.e.,
    \begin{equation}
        a_1\nu_1+a_2\nu_2 =q'(\bar{\rho})(w_1\nu_1+w_2\nu_2) \geq 0 \quad\text{on }\partial\Omega.
    \end{equation}
    From \eqref{eq:characteristicnormals}, the transport field is tangent to the walls and has no incoming characteristics through the exit. Let $\chi(\xi,t;\tau)$ denote the flow generated by $a(x,y,t)$. Along a characteristic that remains in $\Omega$, the solution satisfies
    \begin{equation}
        \begin{aligned}
            &r\left(\chi(\xi,t;\tau),t\right)\\
            &=r(\xi,\tau)
            \exp\left(
            -\int_\tau^t
            \left(a_{1,x}+a_{2,y}\right)
            \left(\chi(\xi,\sigma;\tau),\sigma\right)
            \,d\sigma
            \right).
        \end{aligned}
    \end{equation}
    Together with the outflow boundary conditions, this characteristic representation defines the evolution operators $\mathcal E(t,\tau)$ on $H$. Existence and uniqueness of the associated nonautonomous transport problem follow from the \(L^2\) well-posedness framework of \cite[Thm. 1]{Beals_1987}, under the corresponding boundary and trace hypotheses. The resulting solution operators form a strongly continuous evolution family \(\mathcal E(t,\tau)\) on \(H\).

    For sufficiently regular solutions of the homogeneous system,
    \begin{equation}\label{eq:boundonr}
        \frac{d}{dt}\|r(t)\|_H^2 = - \int_{\partial\Omega}(a\cdot\nu)r^2\,dS - \int_\Omega(\nabla\cdot a)r^2\,dx\,dy.
    \end{equation}
    Since
    \begin{equation}\label{eq:characteristicvelonormal}
        a_1\nu_1+a_2\nu_2\geq0\quad\text{on }\partial\Omega,
    \end{equation}
    the boundary term is nonpositive so,
    \begin{equation}
        \frac{d}{dt}\|r(t)\|_H^2\leq\|a_{1,x}(t)+a_{2,y}(t)\|_{L^\infty(\Omega)}\|r(t)\|_H^2,
    \end{equation}
    and by the definition of $\omega$
    \begin{equation}\label{eq:firstboundonr}
        \frac{d}{dt}\|r(t)\|_H^2\leq2\omega\|r(t)\|_H^2.
    \end{equation}
    Gronwall's inequality yields
    \begin{equation}\label{eq:gronwallineq}
        \|r(t)\|_H^2\leq e^{2\omega(t-\tau)}\|r(\tau)\|_H^2,
    \end{equation}
    therefore,
    \begin{equation}\label{eq:strongevofamproof}
        \|\mathcal E(t,\tau)\|_{\mathcal{L}(H)}\leq e^{\omega(t-\tau)}.
    \end{equation}
    Consider the control operator in \eqref{eq:AandBoperators}. The product rule yields
    \begin{equation}\label{eq:firstboundB}
        \begin{aligned}
            \|\mathcal{B}(t)u\|_H&\leq\|c_1(t)\|_\infty\|u_x\|_2 +\|c_2(t)\|_\infty\|u_y\|_2\\
            &+\|c_{1,x}(t)+c_{2,y}(t)\|_\infty\|u\|_2.
        \end{aligned}
    \end{equation}
    By \cref{ass:nomtrajectory} and \cref{prop:NomTraj}, the coefficient norms are uniformly bounded on \([0,T]\). Consequently, there exists a constant \(C_B>0\), independent of \(t\), such that
    \begin{equation}\label{eq:Bbound}
        \|\mathcal{B}(t)u\|_H\leq C_B\|u\|_U.
    \end{equation}
    Thus, \eqref{eq:boundedB} is proven.    
\end{proof}

\begin{corollary}[Well-posedness of \eqref{eq:LinearModelSS}]\label{cor:ExistenceUniquenessSolution}
    Under the conditions of \cref{prop:AandBops}, for every $r_0\in H$ and control $u\in L^2(0,T;U)$, the controlled linearized system \eqref{eq:LinearModelSS} admits a unique mild solution $r\in \mathcal{C}([0,T];H)$ given by
    \begin{equation}\label{eq:uniquesolr}
        r(t)=\mathcal E(t,0)r_0 + \int_0^t\mathcal E(t,\tau)\mathcal B(\tau)u(\tau)\,d\tau.
    \end{equation}
    Additionally, the solution depends continuously on \(r_0\) and \(u\).
\end{corollary}
\begin{proof}
    By \cref{prop:AandBops}, the homogeneous linearized system admits a strongly continuous evolution family $\mathcal E(t,\tau)$, and $\mathcal B(t)\in\mathcal L(U,H)$ is uniformly bounded. Thus, for every $u\in L^2(0,T;U)$,
    \begin{equation}
        \begin{aligned}
            \int_0^T\|\mathcal B(t)u(t)\|_H\,dt
            &\leq C_B\int_0^T\|u(t)\|_U\,dt\\
            &\leq C_B\sqrt{T}
            \|u\|_{L^2(0,T;U)}<\infty.
        \end{aligned}
    \end{equation}
    Therefore, $\mathcal B(\cdot)u(\cdot) \in L^1(0,T;H)$. A unique mild solution $r\in C([0,T];H)$ is defined by the variation of constants formula, with continuous dependence on the initial condition and control input, and uniqueness follows from uniqueness of the homogeneous evolution family \cite{Curtain_1974,Curtain_1995}.
\end{proof}

\section{Finite-Horizon Linear Quadratic Tracking}\label{sec:LQT}

\subsection{Desired Density Trajectory}
The goal of the controller is to track a desired reference trajectory that encourages faster evacuation. A target that penalizes the remaining density in the domain more aggressively than the uncontrolled nominal solution $\bar{\rho}$ is
\begin{equation}\label{eq:TrackingTraj}
    d = \rho_d - \bar{\rho} = -\alpha\left(1-e^{-t/\tau}\right)\bar{\rho}, \quad 0\leq\alpha\leq1,\, \tau>0,
\end{equation}
where $\alpha$ determines the size of the reduction in density and $\tau$ is a time constant of the rate of reduction. The terminal desired perturbation is denoted by $d_T\in H$. For the prescribed reference \eqref{eq:TrackingTraj}, $d_T=d(T)$. The trajectory $\rho_d$ need not satisfy the nominal problem \eqref{eq:NominalProb}. The controller, instead, minimizes a quadratic tracking cost for the desired perturbation subject to \eqref{eq:LinearModelSS}.

\subsection{Finite Horizon Tracking Problem}
For the system \eqref{eq:LinearModelSS}, consider the optimal tracking control problem on a finite time interval, i.e., for any initial state $r_0\in H$, find a control $u\in L^2(0,T;U)$ which minimizes
\begin{equation}\label{eq:CostFunctional}
    \begin{aligned}
        J(r_0,u) &= \frac{1}{2}\ip{G(r(T)-d_T)}{r(T)-d_T}_H \\
        &+ \frac{1}{2} \int_0^T \big[\ip{Q(r-d)}{r-d}_H + \ip{Ru}{u}_U\big]\,dt,
    \end{aligned}
\end{equation}
where $Q=q_0I_H\in\mathcal{L}(H)$, $G=g_0I_H\in\mathcal{L}(H)$ are bounded, self-adjoint, and nonnegative, and $R=r_uI_U\in\mathcal{L}(U)$ is bounded, self-adjoint, and coercive. The cost functional \eqref{eq:CostFunctional} is minimized by the unique control $u_\mathrm{opt}$, given by
\begin{equation}\label{eq:u_opt}
    u(t)= u_{\rm opt}(t) = -R^{-1}\mathcal{B}(t)^*\big[P(t)r(t)+s(t)\big],
\end{equation}
where $P(t)$ is a self-adjoint state feedback operator and $s(t)$ is the tracking feedforward term which are part of the quadratic affine value function $V$ which is given as
\begin{equation}\label{eq:quadvaluefunction}
    V(r,t) = \frac{1}{2}\ip{P(t)r}{r}_H + \ip{s(t)}{r}_H + c(t),
\end{equation}
where $c(t)$ is a scalar function representing the state-independent component. Applying the finite-horizon quadratic value-function approach to the evolution system \eqref{eq:LinearModelSS}, as in \cite{Curtain_Pritchard_1976}, and equating the quadratic, linear, and state-independent terms yields the following backward equations
\begin{subequations}\label{eq:RiccatiSystem}
    \begin{align}
        -\dot P(t) &= \mathcal{A}(t)^*P(t) + P(t)\mathcal{A}(t) \notag\\
            &\quad - P(t)\mathcal{B}(t)R^{-1}\mathcal{B}(t)^*P(t) + Q, \notag\\
        P(T) &= G, \label{eq:Riccati}\\[1ex]
        -\dot s(t) &= \mathcal{A}(t)^*s(t) \notag\\
            &\quad - P(t)\mathcal{B}(t)R^{-1}\mathcal{B}(t)^*s(t)
            - Qd(t), \notag\\
        s(T) &= -Gd_T, \label{eq:feedforward}\\[1ex]
        -\dot{c}(t) &= \frac{1}{2}\ip{Qd(t)}{d(t)}_H \notag\\
            &\quad - \frac{1}{2}\ip{
            \mathcal{B}(t)R^{-1}\mathcal{B}(t)^*s(t)
            }{s(t)}_H, \notag\\
        c(T) &= \frac{1}{2}\ip{Gd_T}{d_T}_H.
        \label{eq:constterm}
    \end{align}
\end{subequations}
The corresponding closed-loop system is
\begin{equation}\label{eq:closedloopsys}
    \dot{r}(t)=[\mathcal{A}(t) - \mathcal{B}(t)R^{-1}\mathcal{B}(t)^*P(t)]r(t) - \mathcal{B}(t)R^{-1}\mathcal{B}(t)^*s(t).
\end{equation}

\begin{theorem}[Existence and uniqueness of the optimal controller]\label{thm:uniqRiccati}
    Suppose that the conditions of \cref{prop:AandBops} hold on the finite interval $[0,T]$. Let $Q,G\in\mathcal{L}(H)$ be bounded, self-adjoint, and nonnegative, and $R\in\mathcal{L}(U)$ be bounded, self-adjoint, and coercive. Let \(r_0,d_T\in H\) and \(d\in L^2(0,T;H)\). Then, the following conclusions hold:
    \begin{theoremlist}
        \item \label{thm:RiccatiExist} \eqref{eq:Riccati} admits a unique, uniformly bounded, self-adjoint, nonnegative mild solution $P(t)\in\mathcal{L}(H)$.
        \item \label{thm:FeedforwardExist} \eqref{eq:feedforward} admits a unique mild solution $s\in\mathcal{C}([0,T];H)$, and the scalar equation \eqref{eq:constterm} admits a unique solution \(c\in W^{1,1}(0,T)\), with terminal conditions \(s(T)=-Gd_T\) and \(c(T)=\frac12\langle Gd_T,d_T\rangle_H\).
        \item \label{thm:OptimalFeedback} \eqref{eq:closedloopsys} admits a unique mild solution \(r_{\mathrm{opt}}\in \mathcal{C}([0,T];H)\), and the corresponding control \eqref{eq:u_opt} is the unique minimizer of the unconstrained tracking cost \eqref{eq:CostFunctional}.
    \end{theoremlist}
\end{theorem}
\begin{proof}
    By \cref{prop:AandBops}, the homogeneous system associated with \eqref{eq:LinearModelSS} admits a strongly continuous evolution family \eqref{eq:strongevofamproof} and the control operator satisfies \eqref{eq:boundedB}. Since \(R\) is bounded, self-adjoint, and coercive, its inverse \(R^{-1}\in\mathcal L(U)\) exists and is bounded. The strongly continuous evolution family, bounded control operator, and bounded nonnegative state-weighting operators satisfy the hypotheses of the finite-horizon abstract Hilbert-space Riccati framework for evolution systems in \cite{Curtain_Pritchard_1976}, which are inherently independent of the spatial domain and its dimension. It follows that the Riccati equation \eqref{eq:Riccati} admits a unique, uniformly bounded, self-adjoint, nonnegative mild solution \(P(t)\), characterized by
    \begin{equation}\label{eq:Psolution}
        \begin{aligned}
            &P(t) = \mathcal{E}(T,t)^*G\mathcal{E}(T,t)\\
            &+\int_t^T\mathcal{E}(\sigma,t)^*\left[Q-P(\sigma)\mathcal{B}(\sigma)R^{-1}\mathcal{B}(\sigma)^*P(\sigma)\right]\mathcal E(\sigma,t)\,d\sigma.
        \end{aligned}
    \end{equation}
    In particular,
    \begin{equation}\label{eq:boundsofP}
        P(t)=P(t)^*,\quad P(t)\geq0, \quad \sup_{t\in[0,T]}\|P(t)\|_{\mathcal{L}(H)}<\infty,
    \end{equation}
    which establishes \cref{thm:RiccatiExist}.

    Next, define the closed-loop operator
    \begin{equation}\label{eq:closedloopoperator}
        \mathcal{A}_{\mathrm{cl}}(t) = \mathcal{A}(t)-\mathcal{B}(t)R^{-1}\mathcal{B}(t)^*P(t).
    \end{equation}
    Since $\mathcal{B}(t)R^{-1}\mathcal{B}(t)^*P(t)\in\mathcal{L}(H)$ is uniformly bounded, it defines a uniformly bounded perturbation of $\mathcal{A}(t)$ and admits a strongly continuous evolution family $\mathcal{E}_{\mathrm{cl}}(t,\tau)$ \cite{Curtain_Pritchard_1976}. So, \eqref{eq:feedforward} has a unique mild solution
    \begin{equation}\label{eq:feedforwardsolution}
        \begin{aligned}
            s(t)={}&
            -\mathcal{E}_{\mathrm{cl}}(T,t)^*Gd_T\\
            &-\int_t^T
            \mathcal{E}_{\mathrm{cl}}(\sigma,t)^*
            Qd(\sigma)\,d\sigma.
        \end{aligned}
    \end{equation}
    Because $Q$ is bounded and $d\in L^2(0,T;H)$, the integral is well defined, and strong continuity of the evolution family yields $s\in\mathcal{C}([0,T];H)$. Then, \eqref{eq:constterm} admits the unique solution
    \begin{equation}\label{eq:constsolution}
        \begin{aligned}
            c(t)={}&
            \frac{1}{2}\ip{Gd_T}{d_T}_H\\
            &+\frac{1}{2}\int_t^T
            [
            \ip{Qd(\sigma)}{d(\sigma)}_H\\
            &-\ip{\mathcal{B}(\sigma)R^{-1}\mathcal{B}(\sigma)^*s(\sigma)}{s(\sigma)}_H
            ]d\sigma,
        \end{aligned}
    \end{equation}
    which establishes \cref{thm:FeedforwardExist}.

    Now, consider the closed-loop equation
    \begin{equation}\label{eq:closedloopr_opt}
        \dot r_{\mathrm{opt}}(t)=\mathcal A_{\mathrm{cl}}(t)r_{\mathrm{opt}}(t)-\mathcal{B}(t)R^{-1}\mathcal{B}(t)^*s(t).
    \end{equation}
    The existence of \(\mathcal E_{\mathrm{cl}}(t,\tau)\), together with the regularity of \(s\), implies by the variation-of-constants formula that \eqref{eq:closedloopr_opt} admits a unique mild solution \(r_{\mathrm{opt}}\in C([0,T];H)\). Consider an arbitrary, admissible control \(u\in L^2(0,T;U)\), where $u_r$ is the solution to the state feedback mapping
    \begin{equation}\label{eq:statefeedbackmap}
        u_r(t,r) = -R^{-1}\mathcal{B}(t)^*[P(t)r+s(t)].
    \end{equation}
    Then, using \eqref{eq:quadvaluefunction} along with the \eqref{eq:Riccati}, \eqref{eq:feedforward}, \eqref{eq:constterm} yields the completion of squares identity
    \begin{equation}\label{eq:completionofsquares}
        \begin{aligned}
            J(r_0,u)-V(r_0,0) =\frac{1}{2}\int_0^T \Big\langle R\bigl[u(t)-u_r(t,r(t))\bigr],\\
            u(t)-u_r(t,r(t))
            \Big\rangle_U\,dt.
        \end{aligned}
    \end{equation}
    By coercivity of $R$,
    \begin{equation}\label{eq:coercivityofR}
        J(r_0,u)-V(r_0,0)\geq\frac{r_u}{2}\int_0^T\|u(t)-u_r(t,r(t))\|_U^2\,dt\geq0.
    \end{equation}
    For \eqref{eq:u_opt}, $u(t)=u_{\rm opt}(t)=u_r(t,r_\mathrm{opt}(t))$ and the integral vanishes. Hence,
    \begin{equation}\label{eq:inequalityonJ}
        J(r_0,u_{\mathrm{opt}})=V(r_0,0)\leq J(r_0,u),
    \end{equation}
    for every admissible $u$. Additionally, equality requires that $u(t)=u_r(t,r(t))$ and uniqueness of the closed-loop solution implies $r=r_\mathrm{opt}$, so $u=u_\mathrm{opt}$. Thus, the feedback \eqref{eq:u_opt} is the unique optimal control, establishing \cref{thm:OptimalFeedback}.
\end{proof}

\section{Numerical Simulation Results}\label{sec:Results}

\begin{figure*}[t!]
    \centering
    \begin{subfigure}{0.24\textwidth}
            \centering
            \includegraphics[width=\textwidth]{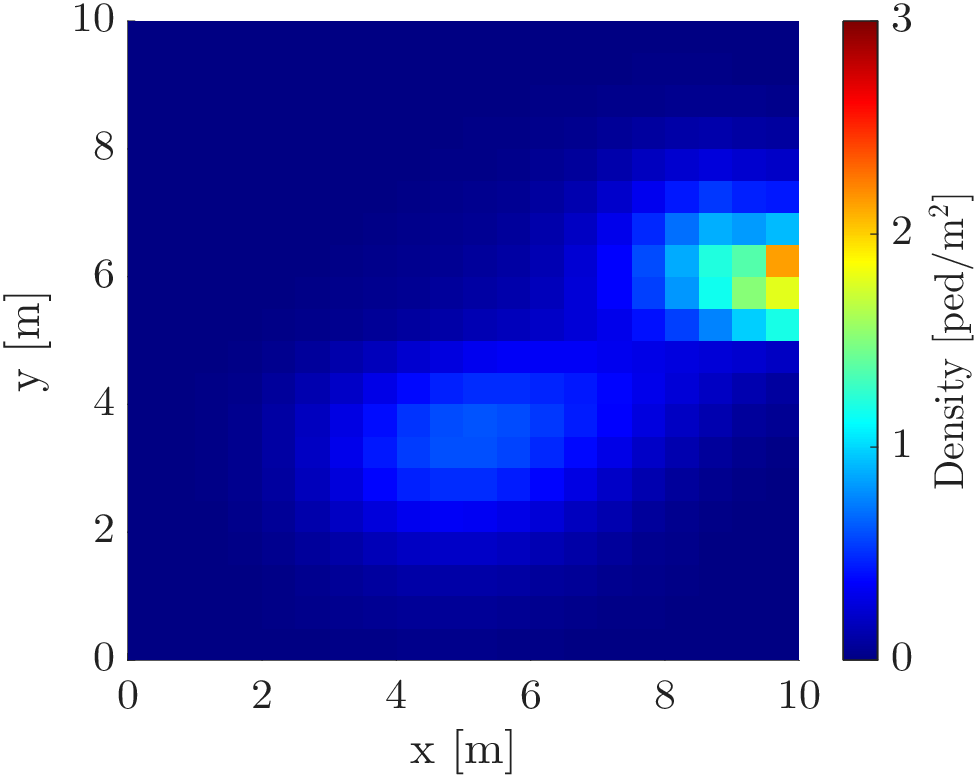}
            \caption{Uncontrolled, t = 3s}
            \label{fig:UC3}
    \end{subfigure}
    \begin{subfigure}{0.24\textwidth}
            \centering
            \includegraphics[width=\textwidth]{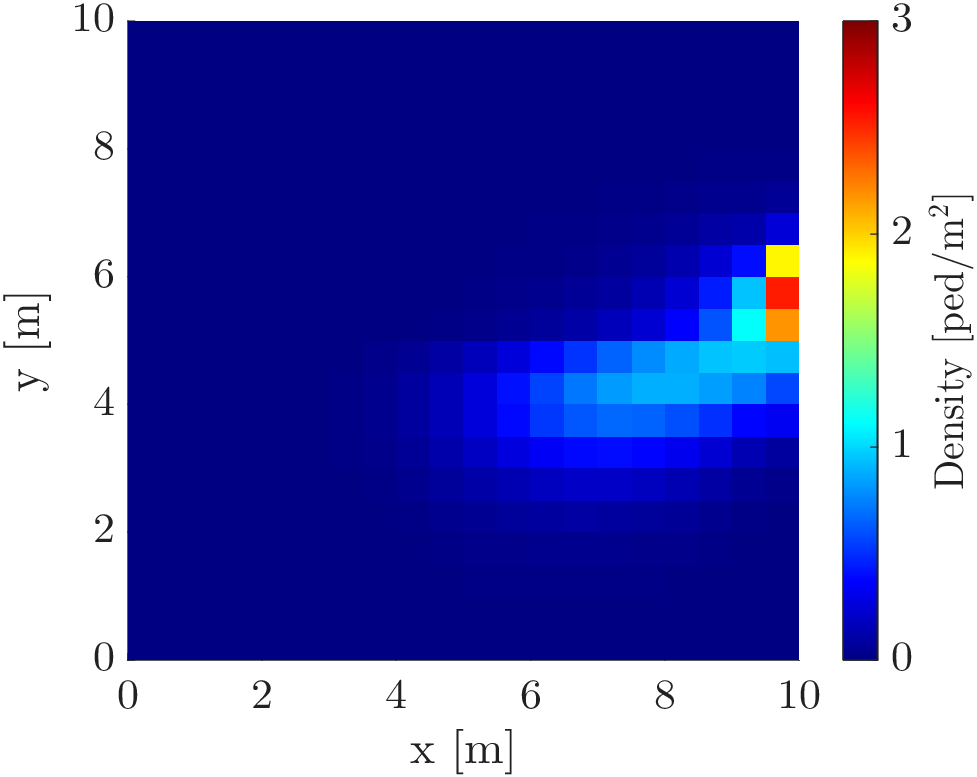}
            \caption{Uncontrolled, t = 6s}
            \label{fig:UC6}
    \end{subfigure}
    \begin{subfigure}{0.24\textwidth}
            \centering
            \includegraphics[width=\textwidth]{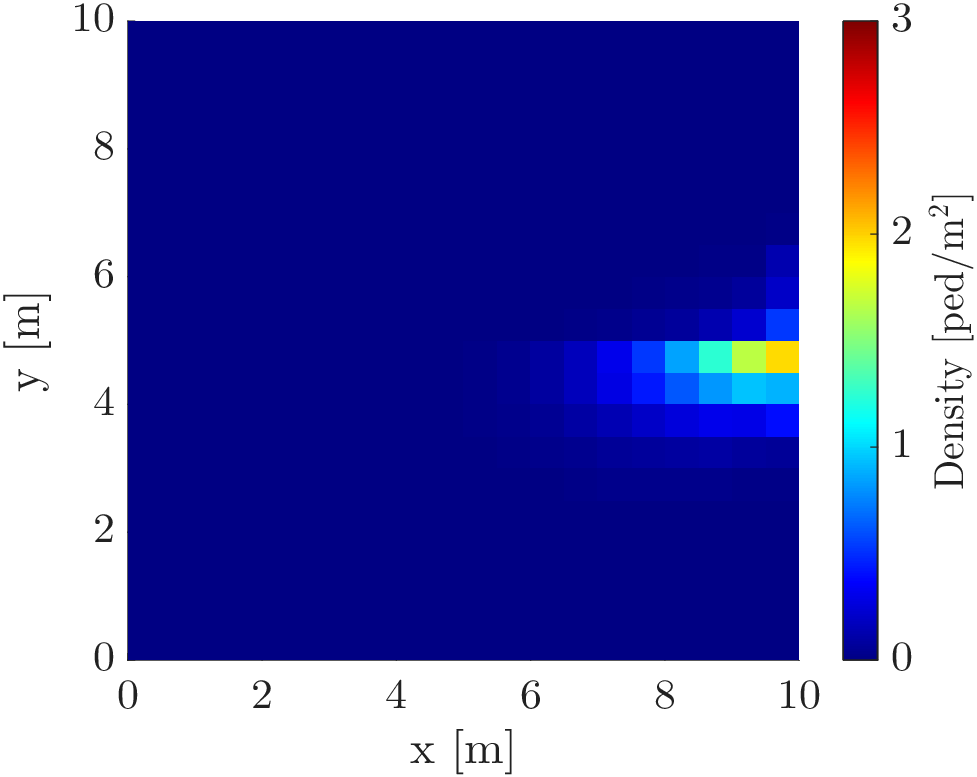}
            \caption{Uncontrolled, t = 9s}
            \label{fig:UC9}
    \end{subfigure}
    \begin{subfigure}{0.24\textwidth}
            \centering
            \includegraphics[width=\textwidth]{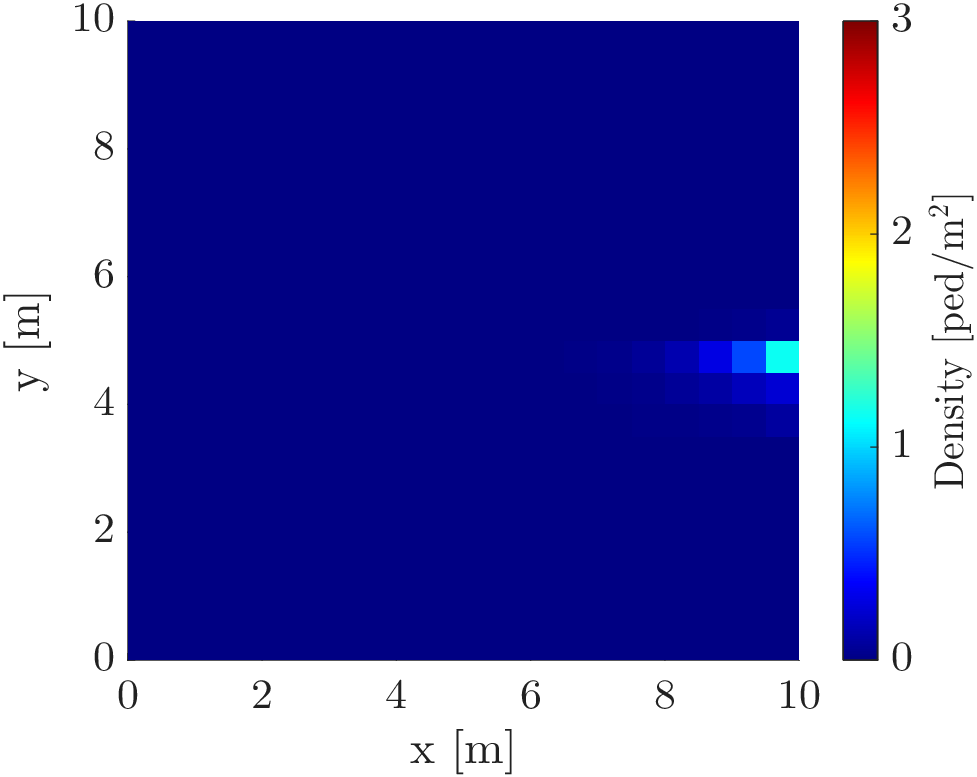}
            \caption{Uncontrolled, t = 12s}
            \label{fig:UC12}
    \end{subfigure}
    \begin{subfigure}{0.24\textwidth}
            \centering
            \includegraphics[width=\textwidth]{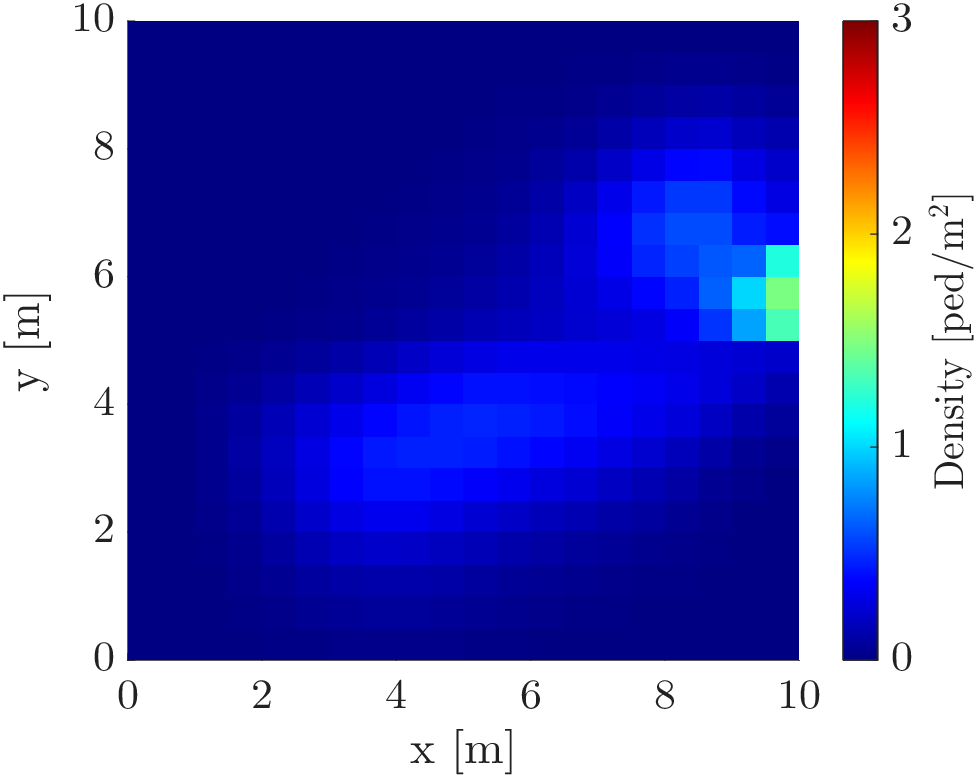}
            \caption{Controlled, t = 3s}
            \label{fig:C3}
    \end{subfigure}
    \begin{subfigure}{0.24\textwidth}
            \centering
            \includegraphics[width=\textwidth]{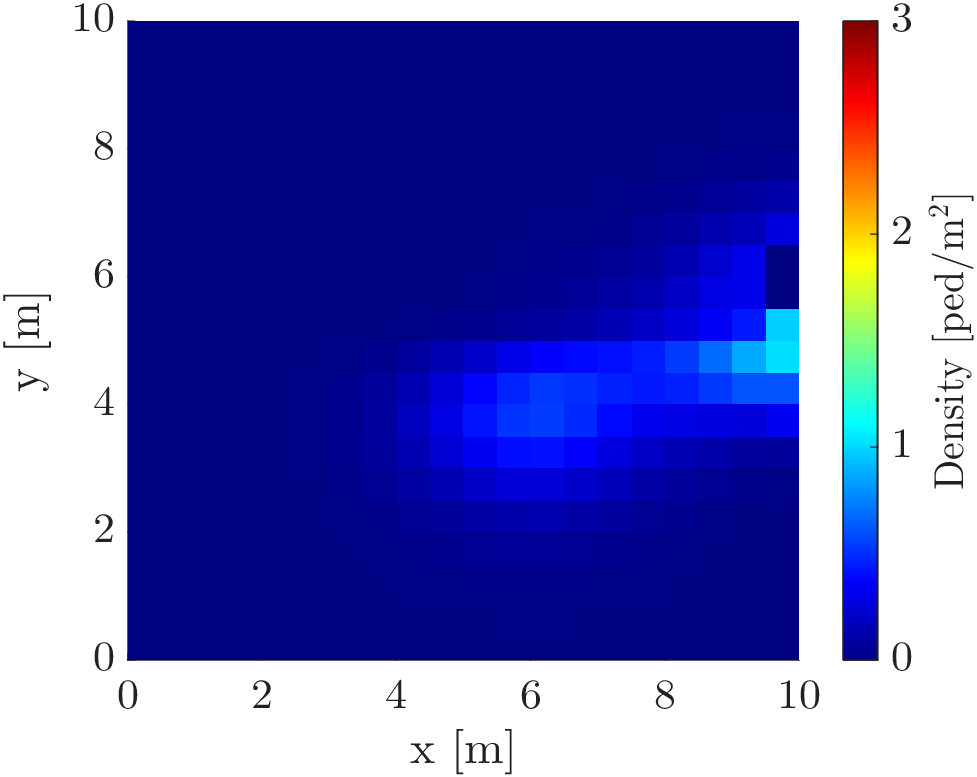}
            \caption{Controlled, t = 6s}
            \label{fig:C6}
    \end{subfigure}
    \begin{subfigure}{0.24\textwidth}
            \centering
            \includegraphics[width=\textwidth]{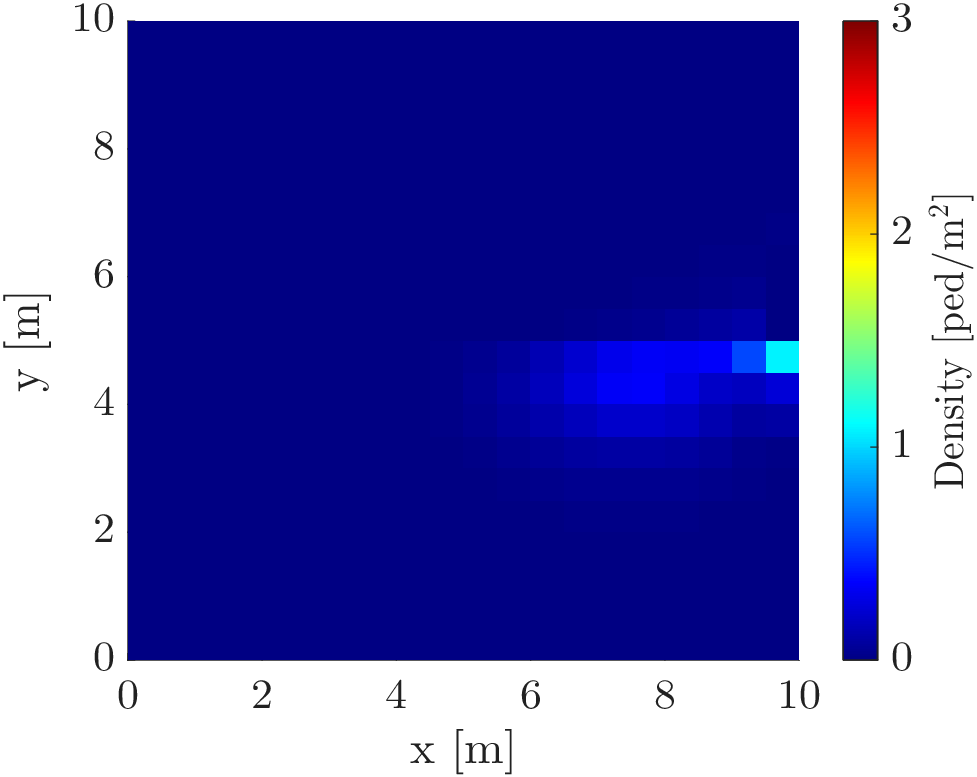}
            \caption{Controlled, t = 9s}
            \label{fig:C9}
    \end{subfigure}
    \begin{subfigure}{0.24\textwidth}
            \centering
            \includegraphics[width=\textwidth]{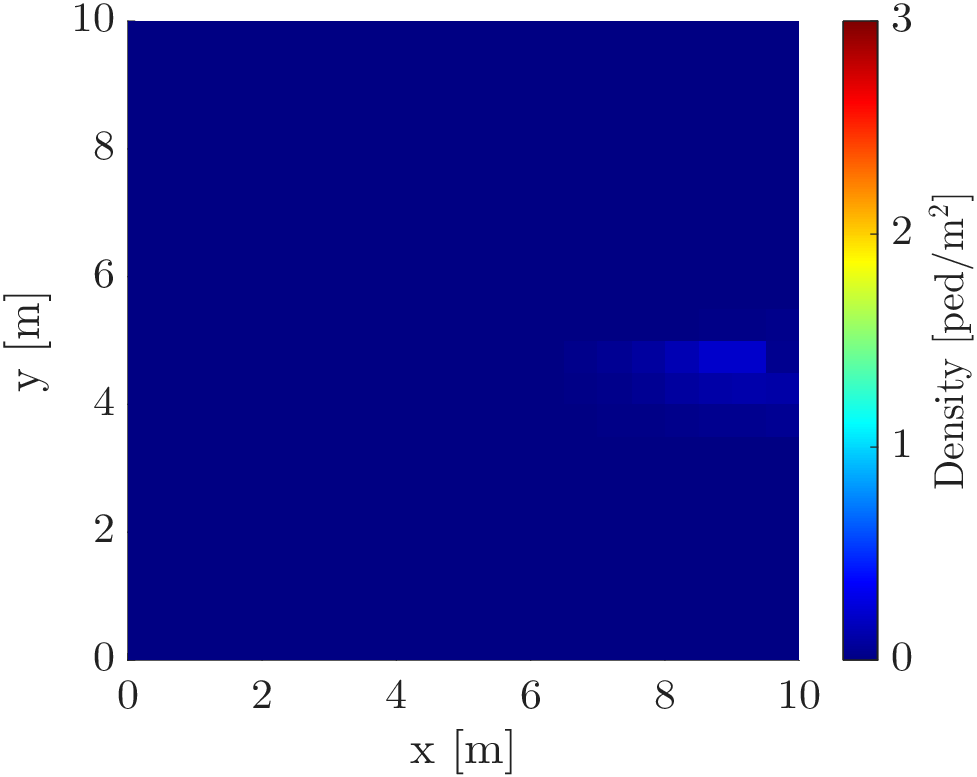}
            \caption{Controlled, t = 12s}
            \label{fig:C12}
    \end{subfigure}
    \caption{Total density profile for the uncontrolled scenario (a-d) and controlled scenario (e-h).}
    \label{fig:densityresults}
\end{figure*}

\begin{figure*}[ht!]
    \centering
    \begin{subfigure}{0.24\textwidth}
            \centering
            \includegraphics[width=\textwidth]{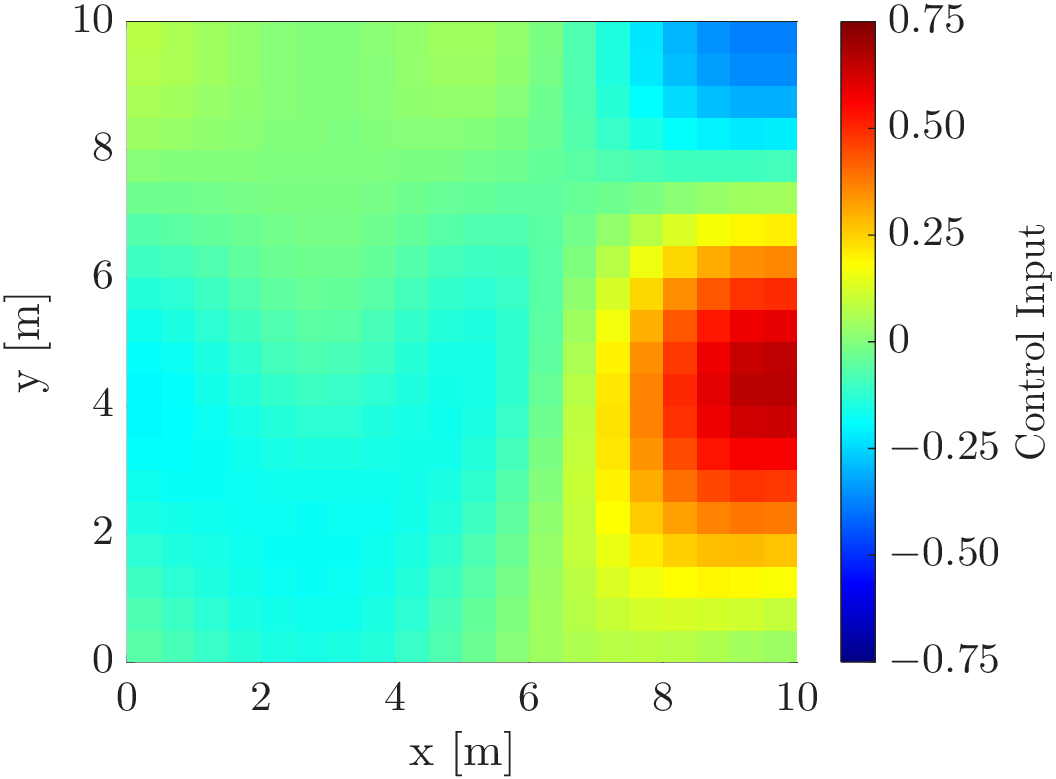}
            \caption{t = 3s}
            \label{fig:B3s}
    \end{subfigure}
    \begin{subfigure}{0.24\textwidth}
            \centering
            \includegraphics[width=\textwidth]{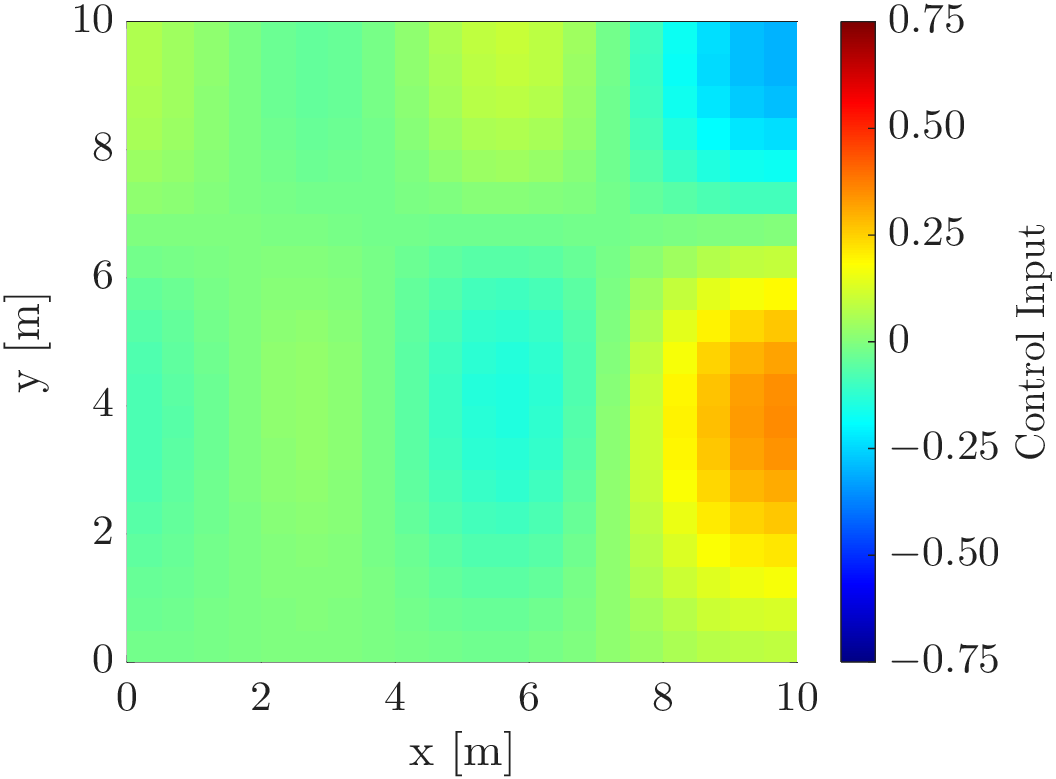}
            \caption{t = 6s}
            \label{fig:B6s}
    \end{subfigure}
    \begin{subfigure}{0.24\textwidth}
            \centering
            \includegraphics[width=\textwidth]{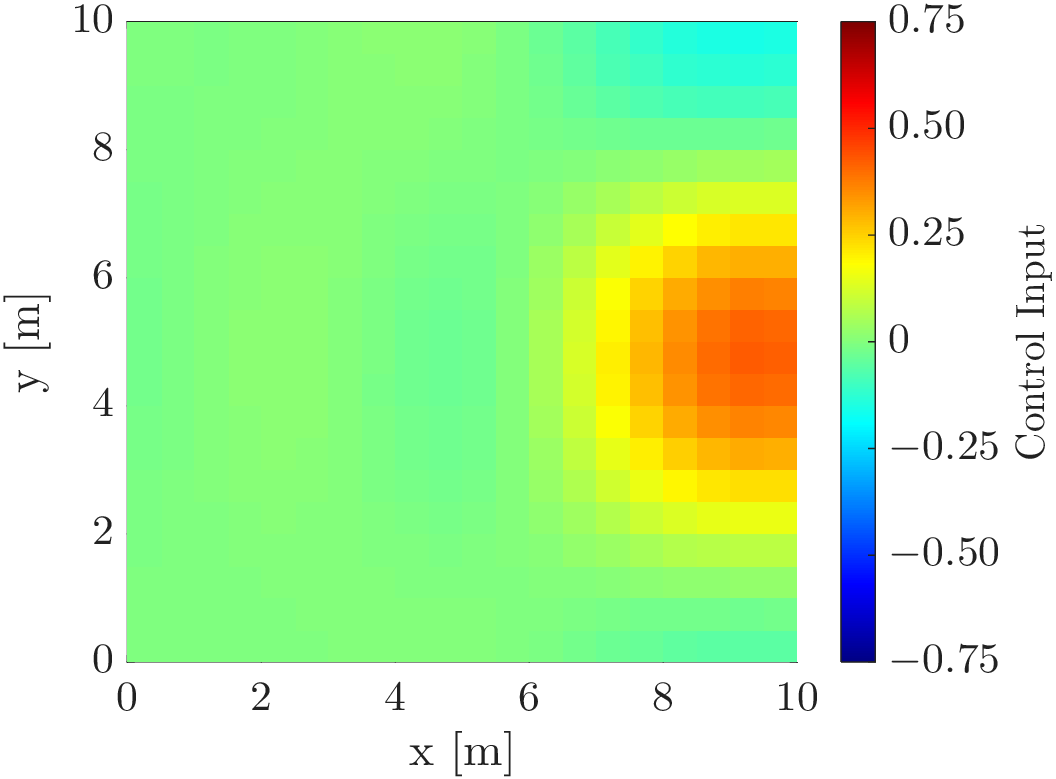}
            \caption{t = 9s}
            \label{fig:B9s}
    \end{subfigure}
    \begin{subfigure}{0.24\textwidth}
            \centering
            \includegraphics[width=\textwidth]{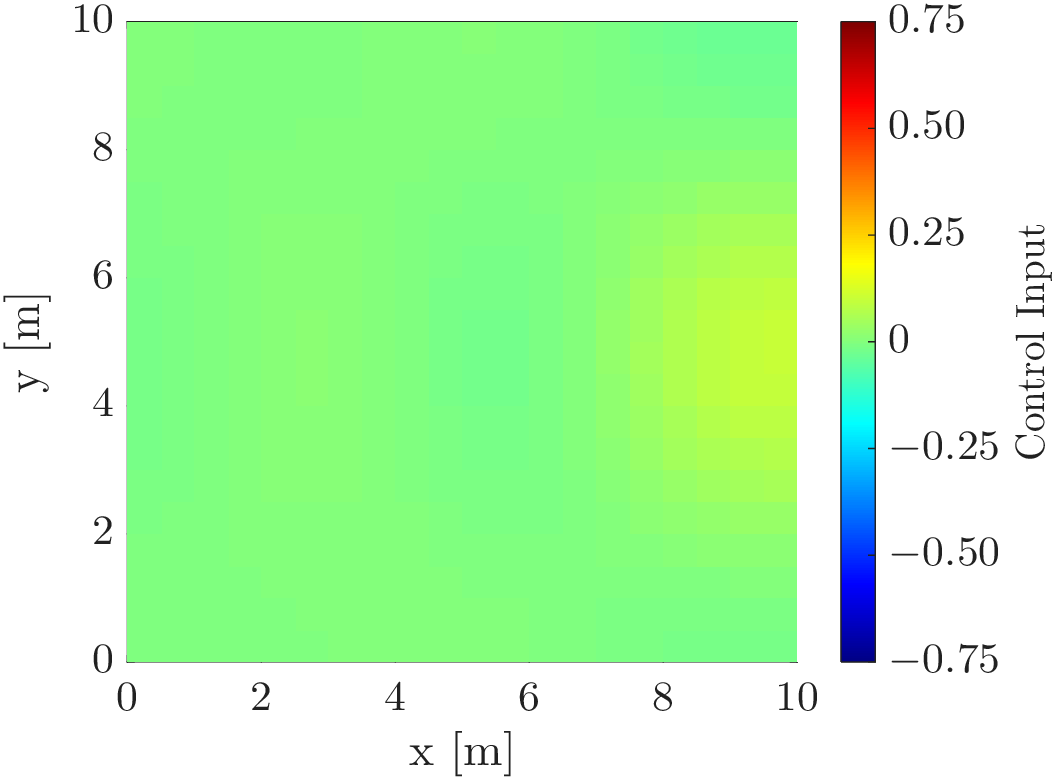}
            \caption{t = 12s}
            \label{fig:B12s}
    \end{subfigure}
    \caption{Control input $u_\mathrm{opt}$ at different time instants.}
    \label{fig:contol}
\end{figure*}

\subsection{Numerical Scheme}
The domain \(\Omega\) is discretized using a uniform Cartesian grid with \(N_x\times N_y\) finite-volume cells, where $N_x=N_y=20$. The routing problem \eqref{eq:EllipticRouteProb} is solved using a finite-volume discretization of its Hopf–Cole transformation and a finite-difference approximation of the resulting elliptic equation \cite{Leveque_2007}. The nonlinear conservation law \eqref{eq:NonlinearCtrlModel} is discretized using a first-order, upwind finite-volume method with explicit Euler time integration \cite{Leveque_2002}.

The nominal trajectory is obtained by simulating the uncontrolled nonlinear model. Linearizing the discrete fluxes about this trajectory yields the discrete-time counterpart of the time-varying system \eqref{eq:LinearModel} as
\begin{equation}\label{eq:discretetimevaryingsys}
    r_{k+1}=A_kr_k+B_ku_k,
\end{equation}
where \(A_k\) and \(B_k\) are the discrete state and control matrices, respectively. The finite-dimensional LQT problem is solved using a backward, discrete-time Riccati recursion \cite{Anderson_1989} of \eqref{eq:RiccatiSystem} and then the feedback is applied forward in time.

\subsection{System Parameters and Initial Condition}

The domain $\Omega$ is a square room where $X=Y=10$ m. The exit is a $2$ m wide opening located at $\Ge=10\times (4,6)$ m. The maximum pedestrian velocity and density are $V_{\max}=1$ m/s and $\rho_{\max}=6$ ped/m$^2$, respectively. The values of the parameters in \eqref{eq:EllipticRouteProb} are $\delta=1$ and $\theta=0.05$. The desired trajectory parameters in \eqref{eq:TrackingTraj} are $\alpha=0.9$ and $\tau=2$. The values of the weights in \eqref{eq:CostFunctional} are $Q=35$, $R=0.05$, and $G=10$.

The initial pedestrian density is prescribed as the superposition of two Gaussian distributions,
\begin{equation}\label{eq:simulation_initial_condition}
    \begin{aligned}
    \rho_0(x,y)
    ={}&0.60\exp\left(
    -\left(\frac{x-2.5}{2}\right)^2
    -\left(\frac{y-2.5}{1.8}\right)^2
    \right)\\
    &+0.75\exp\left(
    -\left(\frac{x-7.5}{2}\right)^2
    -\left(\frac{y-7.5}{1.8}\right)^2
    \right),
    \end{aligned}
\end{equation}
which represents two groups of pedestrians initially concentrated near opposite corners of the room.

\subsection{Results}

The density profiles for the uncontrolled and controlled linear model can be seen in \cref{fig:densityresults}. In the uncontrolled case, the convergence of the two groups toward the exit leads to a buildup of density, as seen in \cref{fig:UC3,fig:UC6,fig:UC9}. The control case, on the other hand, prevents this buildup, as seen in \cref{fig:C3,fig:C6,fig:C9,fig:C12}. The controller reduces the maximum density from 2.75 ped/m$^2$ in the uncontrolled case to 1.60 ped/m$^2$. 

The control input $u$, which is the variation of $b$ from its nominal value, is shown in \cref{fig:contol}. The controller slows down the group of pedestrians in the lower left and upper right of the room, while increasing the speed of the pedestrians exiting at the beginning of the simulation. The maximum and minimum values of the control are 0.71 and -0.60, respectively. This corresponds to a maximum possible walking speed (subject to density) between 0.40 m/s and 1.71 m/s, which is close to the average values of relaxed and fast pedestrians from \cite{Helbing_2000}.

\begin{figure}
    \centering
    \includegraphics[width=\columnwidth]{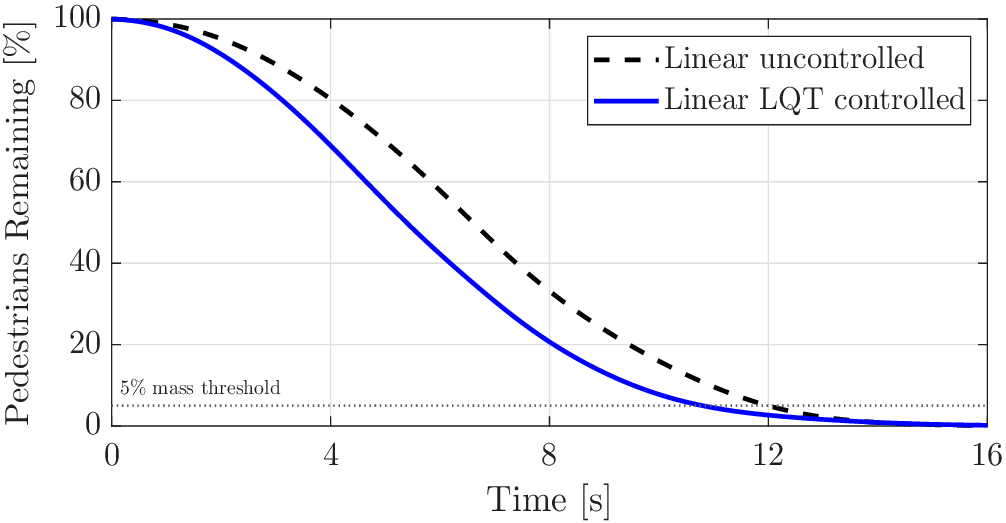}
    \caption{Percentage of pedestrians remaining in the room.}
    \label{fig:percentmassremain}
\end{figure}

The percentage of pedestrians left in the room is shown in \cref{fig:percentmassremain}. The controller, tracking a faster evacuation trajectory, is able to achieve 95$\%$ pedestrian evacuation 10$\%$ quicker.

\section{Conclusions and Future Work}\label{sec:Conc}

This paper presented a novel control strategy for pedestrian evacuation governed by a two-dimensional PDE. Starting from a nonlinear model, a linear model in the free-flow regime was derived. Then, a finite-horizon tracking problem was formulated and an optimal controller was developed. The spatially-varying speed controller was shown to improve evacuation time and reduce maximum density in the domain.

Future work will focus on extending this approach to control design for the nonlinear model, and to examining the closed-loop stability of the nonlinear control system. Also, different scenarios will be considered, as in, e.g., the congested regime.

\bibliographystyle{IEEEtran}
\bibliography{references}
\end{document}